\documentclass[aps,prb,showpacs,twoside,twocolumn,10pt,nofootinbib]{revtex4-2}
\usepackage[colorlinks=true, citecolor=blue, urlcolor=blue ]{hyperref}
\usepackage{times,epsfig,amssymb,amsfonts,amsmath,bm,subfigure,mathtools,amsthm,braket,soul,enumitem,xcolor,physics,graphics,graphicx,tikz}
\UseRawInputEncoding
\usepackage[normalem]{ulem}
\usepackage{comment}
\usepackage{epstopdf}
\usepackage{relsize}
\usepackage{orcidlink}

\begin{document}

\title{Frequency-selective spreading and breaking of a confined Ising string}

\author{Tanoy Kanti Konar$^{1}$\orcidlink{0000-0002-8188-0745}}
\email{tanoy.kanti.konar@uj.edu.pl}
\author{Jakub Zakrzewski$^{1,2}$\orcidlink{0000-0003-0998-9460}}
\email{jakub.zakrzewski@uj.edu.pl}

\affiliation{$^{1}$Instytut Fizyki Teoretycznej, Wydzia\l{} Fizyki, Astronomii i Informatyki Stosowanej, Uniwersytet Jagiello\'nski, \L{}ojasiewicza 11, PL-30-348 Krak\'ow, Poland}
\affiliation{$^{2}$Mark Kac Complex Systems Research Center, Jagiellonian University in Krak\'ow, PL-30-348 Krak\'ow, Poland}

\begin{abstract}
We study the nonequilibrium dynamics of a confined string in a one-dimensional ferromagnetic Ising chain under the influence of a periodically modulated longitudinal field and a weak transverse field. We show that the drive frequency controls the string's evolution across three regimes starting from a finite domain of reversed spins bounded by two domain walls. Landau-Zener transitions control the quantized bubble nucleation in the string interior caused by repeated passing through avoided crossings under slow driving. Two different resonant processes appear at intermediate frequencies: (i) photon-assisted string breaking, in which the drive provides the energy needed to nucleate an interior bubble and split the string into daughter fragments, and (ii) photon-assisted spreading, in which the original domain walls propagate ballistically across the chain without forming new walls. We provide the resonance conditions for photon-assisted spreading by projecting the dynamics onto the two-domain-wall subspace, which also explains the string breathing seen away from resonance.  We demonstrate that a period-averaged effective Ising Hamiltonian with a Bessel-renormalized transverse field governs the dynamics in the high-frequency realm, regaining time-independent string dynamics and enabling string breaking to be suppressed by adjusting the drive parameters. 
\end{abstract}

\maketitle

\section{Introduction}
\label{sec:intro}

Feynman proposed using controllable quantum systems to simulate quantum dynamics that are difficult to reproduce on classical computers~\cite{feynman2018simulating}. This proposal has motivated theoretical and experimental work on the quantum simulation of lattice gauge theories (LGTs) \cite{Martinez2016,Dalmonte2016,pichler_prx_2016,Banuls2020,jad_prl_2020,Aidelsburger2021,halimeh2025}. Several simulations of LGTs have been performed using tensor networks~\cite{rico_prl_2014,Chanda20,Magnifico2021,chanda_prb_2024} and in quantum simulators~\cite{Zhou2022,Mildenberger2025,Meth2025,cataldi_prl_2026}, including models that capture aspects of quantum chromodynamics (QCD)~\cite{Rajagopal1993,bauer_prxq_2023,GonzalezCuadra2025}. One such phenomenon is confinement. A color flux tube connects a quark and an antiquark, and its energy grows approximately linearly with their separation. At sufficiently large separations, the energy stored in the tube can support the creation of an additional quark-antiquark pair, allowing the original string to break. This mechanism has motivated studies of both the static signatures and the real-time dynamics of \emph{string breaking} in quantum simulators~\cite{Luo_pra_2020,Chanda20,Tan2021,vovrosh_prxq_2022,Birnkammer2022}. 

The one-dimensional transverse-field Ising model provides a simple setting for studying confinement. Near its quantum critical point and at zero longitudinal field, its low-energy continuum limit admits a Majorana fermion description~\cite{Rakovszky2016}. In the ordered phase, a longitudinal field lifts the degeneracy between the two magnetization orientations. A domain polarized against the field then costs an energy proportional to its length, producing a linear confining potential between its two bounding domain walls. Kormos \emph{et al.} demonstrated how this mechanism shapes the dynamics following a quantum quench~\cite{Kormos2016}. Subsequent work has explored confinement in Ising chains and lattice gauge theories~\cite{Lagnese2020,lagnese_prb_2021,Knaute_prb_2023,Sharma2025,mallick_prb_2025,pave_prb_2025,Johansen_prb_2026,pagni2026,Ge_prb_2026,jiang_prd_2026,pavesic2026,jiang2026}, while an explicit mapping to a lattice gauge model has clarified the connection between domain-wall and gauge-theory dynamics~\cite{lerose_prb_2020}.

Verdel \emph{et al.} investigated how a string fragments in Ising chains with short- and long-range interactions and further characterized the dynamics of string breaking~\cite{verdel_prb_2020,verdel_prl_2023}. Experiments have probed string dynamics in trapped-ion quantum simulators~\cite{Liu_prl_2025,De2026} and superconducting circuits~\cite{Cochran2025}. Ising chains also provide access to low-energy scattering through collisions between mesons formed by bound pairs of domain walls~\cite{Surace2021,karpov_prr_2022,Milsted_prxq_2022,Jha_prr_2025,Bennewitz2025,Surace2026}. Rydberg-atom arrays offer a complementary platform for investigating lattice gauge dynamics~\cite{zeno_prl_2025,li2026}.

A time-dependent longitudinal field provides direct control over the string tension. Sweeping the field across the first-order transition can induce \emph{bubble nucleation} in a false vacuum. Near an isolated avoided crossing, the transfer of population into a bubble configuration admits an effective two-level Landau-Zener (LZ) description~\cite{sinha_prb_2021,Vodeb2025,chao_prl_2026}. Surace \emph{et al.} studied a related ramp protocol for a finite string bounded by static charges, focusing on the dynamics in its interior. In that setting, the field sweep drives string breaking through an avoided crossing at a characteristic longitudinal field~\cite{Surace_prxq_2026}.

In this work, we ask whether the frequency of a periodic drive can select between motion of the original domain walls and the creation of a new wall pair as a Floquet approach has been studied in a \(\mathbb{Z}_2\) LGT~\cite{Schweizer2019}. We prepare a finite domain of reversed spins in an Ising chain and modulate the longitudinal field sinusoidally. The modulation changes the string tension, while the transverse field allows spins to flip both at the endpoints and in the interior. Unlike a single ramp, the periodic drive can sweep the string through the same resonance repeatedly. At intermediate frequencies, it can also supply discrete energy quanta that couple different string configurations. Such periodic driving has been extensively studied in the context of  prethermalization, many-body localization, transport properties, and  other quantum technologies~\cite{Bukov2015,bukov_prb_2016,howell_prl_2019,Fleckenstein_prb_2021,piotr_prb_2023,de_prb_2024}.  

We identify three frequency regimes. Under slow driving, repeated passages through avoided crossings nucleate true-vacuum bubbles inside the initial string. At intermediate frequencies, distinct resonances govern \emph{photon-assisted spreading} and \emph{photon-assisted string breaking}. Spreading occurs when the drive compensates the energy cost of moving an endpoint by one lattice site. The distribution of string lengths then broadens ballistically while the domain-wall number remains close to two. Away from the hopping resonances, the endpoints undergo bounded oscillations that give rise to string breathing. Breaking occurs when the drive compensates the energy cost of nucleating a bubble in the string interior. The resulting domain-wall pair splits the original string into two daughter strings. Finally, at high frequencies, a period average in the rotating frame yields a static Ising Hamiltonian with a dressed transverse field. The mean longitudinal field sets the leading string-breaking resonance, while the dressed transverse field controls the spin-flip amplitude. Tuning this amplitude near a zero of its Bessel-function renormalization suppresses string breaking to leading order.

The paper is organized as follows. We introduce the model in Sec.~\ref{sec:system_and_string} defining also the initial string state and the observables used to track the domain walls. We then analyze bubble nucleation under slow driving in Sec.~\ref{sec:slow_drive}. Section~\ref{sec:midium_drive} describes the resonances in photon-assisted spreading and breaking, identifying their signatures in the domain-wall number, string-length distribution, and entanglement dynamics. Section~\ref{sec:large_drive} presents the high-frequency effective Hamiltonian and compares its predictions with the time-independent dynamics. Finally, we summarize our result in Sec.~\ref{sec:conclusion}.

\section{System information and string state}
\label{sec:system_and_string}
We consider the ferromagnetic quantum Ising chain in a periodically driven longitudinal magnetic field. Its Hamiltonian is written as
\begin{equation}
    H(t)=-J\sum_i \sigma_i^z\sigma_{i+1}^z-h_z(t)\sum_i \sigma_i^z-h_x\sum_i \sigma_i^x,
    \label{eq:ising}
\end{equation} where \(J>0\) is the ferromagnetic coupling and \(\sigma_i^\alpha\), with \(\alpha\in\{x,y,z\}\), denotes a Pauli operator at site \(i\). The longitudinal field varies as \(h_z(t)=h_0+A\cos(\omega t)\), and we consider a weak transverse field satisfying \(h_x\ll J\). In equilibrium, the chain undergoes a continuous quantum phase transition at \(h_z=0\) and \(h_x=J\), separating the ferromagnetic phase (\(h_x<J\)) from the paramagnetic phase (\(h_x>J\)). For \(h_x<J\), tuning the longitudinal field through zero induces a first-order transition between ground states with opposite longitudinal magnetizations, which shows several exotic universal phenomena in the dynamical scenarios~\cite{Pelissetto_prb_2025,Pelissetto_prb_2025_b,Pelissetto_prb_2026}. Note that throughout the paper, we consider periodic boundary conditions.

\emph{String state.} We prepare the chain in a state with two domain walls enclosing a contiguous domain of down spins. The endpoints \(m\) and \(n\) specify both the position of the string and its length \(l=n-m+1\). The corresponding basis state is written as
\begin{equation}
|m,n\rangle=|\uparrow\cdots\uparrow\underbrace{\downarrow_m\cdots\downarrow_n}_{l=n-m+1}\uparrow\cdots\uparrow\rangle,
\label{eq:mn}
\end{equation}
where \(\sigma_z\ket{\uparrow(\downarrow)}=+(-)\ket{\uparrow(\downarrow)}\). We choose the initial state \(|\Psi(0)\rangle=|m_0,n_0\rangle\), with the initial string length \(l_0=n_0-m_0+1\). Note that the string is an excited state of \(H(0)\) while the region outside the string is closer to the ground state of \(H(0)\).

\emph{String evolution.} We evolve the initial string state \(\ket{\Psi(0)}=\ket{m_0,n_0}\) under the Hamiltonian in Eq.~\eqref{eq:ising}. The transverse field \(h_x\) induces spin flips that can move the two initial domain walls or create additional domain-wall pairs. To track these processes, we evaluate the local domain-wall density 
\begin{equation}
    \nu_i=  \frac{1}{2}\big [{1-\big\langle\sigma_i^z\sigma_{i+1}^z}\big\rangle_t\big ],
\end{equation}
where \(\langle O\rangle_t=\bra{\Psi(t)}O\ket{\Psi(t)}\). The quantity \(\nu_i(t)\) is the probability of finding a domain wall on the bond \((i,i+1)\). Summing over all bonds gives the expected total number of domain walls, \(\nu(t)=\sum_i\nu_i(t)\), with \(\nu(0)=2\). Now, due to evolution, there are two types of phenomena that emerge: (i) \emph{String breaking} occurs when an up-spin domain forms in the interior of the down-spin string. The resulting pair of domain walls splits the original string into two daughter strings. (ii) \emph{String spreading} occurs when the original domain walls move apart, increasing the string length while preserving the domain-wall number. Such an effect can be captured through the total number of domain walls. We also monitor the longitudinal magnetization per site, \(m_z(t)=N^{-1}\sum_i\langle\sigma_i^z\rangle_t\), which measures the instantaneous population imbalance between up and down spins. Successive flips of the same spin can therefore cancel in \(m_z(t)\). In order to understand the non-local correlation generation during evolution and to quantify entanglement across the center of the chain, we divide the system into two halves, \(A\) and \(B\), and compute the von-Neumann entropy \(S(t)=-\operatorname{Tr}\bigl[\rho_A(t)\log\rho_A(t)\bigr]\), where \(\rho_A(t)=\operatorname{Tr}_B\bigl[\ket{\Psi(t)}\bra{\Psi(t)}\bigr]\) is the reduced density matrix of \(A\). In our numerical analysis, we perform the time evolution using the Chebyshev method~\cite{Fehske08} with a time step \(dt=\min(0.1, 2\pi/(50\omega))\) and update the spectral bound of the time-dependent Hamiltonian at every \(10\) steps, assuming that its change over such a small time interval is negligible.

In the absence of time-dependent driving, Ref.~\cite{verdel_prb_2020} identifies the resonance condition \(h_0=kJ/(l-l_s)\), with \(1+k/2\le l_s\le l-k/2\), where \(k\) is the number of domain walls created inside the string and \(l_s\) is the number of down spins that remain. In particular, \(h_0=J\) is one of the string-breaking resonance conditions when \(h_x\ll J\). To isolate the effect of periodic driving, we choose parameters away from the resonances of the corresponding time-independent model.

\section{Slow driving: quantized bubble nucleation inside the string}
\label{sec:slow_drive}
We first consider the low-frequency regime, \(\omega\lesssim 10^{-2}J\), in which the longitudinal field \(h_z(t)=h_0+A\cos(\omega t)\) varies slowly over the interval \([h_0-A,h_0+A]\). For \(h_z>0\), the field favors up spins. In the initial state \(\ket{m_0,n_0}\), the string of \(l_0=n_0-m_0+1\) down spins therefore forms a finite domain of false vacuum surrounded by the true vacuum.

As the longitudinal field varies, the intact string can come into resonance with a configuration containing a bubble of up spins in its interior. The transverse field couples these configurations through spin flips. If the sweep traverses the resulting avoided crossing adiabatically, a true-vacuum bubble can form and split the initial string into two daughter strings. Near an isolated crossing, this process admits a Landau--Zener description analogous to that used for ramps across a first-order transition in Refs.~\cite{sinha_prb_2021,Surace_prxq_2026}. Here, the finite length of the false-vacuum domain limits the size of the bubble. We therefore begin by determining the minimum initial string length required for resonant bubble nucleation within the field window.

\emph{Resonant states.} For \(h_z>0\), the \(l_0=n_0-m_0+1\) down spins of the initial string \(\ket{m_0,n_0}\) point against the longitudinal field and form a finite false-vacuum domain. Flipping \(q\) consecutive spins strictly inside the string creates a true-vacuum bubble bounded by two additional domain walls. If \(j\) denotes the first flipped site, the bubble state is \(\ket{B_j^{(q)}}=\bigl(\prod_{r=j}^{j+q-1}\sigma_r^x\bigr)\ket{m_0,n_0}\). At \(h_x=0\), creating the two domain walls costs \(4J\), while aligning \(q\) spins with the field lowers the longitudinal-field energy by \(2q h_z(t)\). The energy of the bubble relative to the intact string is therefore given by
\begin{equation}
    \epsilon_q(t)=E_{B_j^{(q)}}(t)-E_S(t)=4J-2q h_z(t).
\end{equation}
The two configurations are degenerate when \(h_z(t)=2J/q\), with \(q\) a positive integer. For weak \(h_x\), the transverse field first couples them at order \(q\), since they differ by \(q\) spin flips. Now, an interior bubble must leave at least one down spin on each side, so its starting site satisfies \(m_0+1\leq j\leq n_0-q\). A string of length \(l\geq q+2\) thus admits \(M_q=l-q-1\) distinct positions for a bubble of size \(q\). The minimum string length for the \(q\)th-order nucleation process is therefore \(l_{\min}=q+2\), provided the field sweep reaches the corresponding resonance. An isolated bubble of \(q\) down spins in the surrounding up-spin background costs \(4J+2q h_z(t)\), which remains positive throughout any sweep with \(h_z(t)>0\); hence no bubble nucleation occurs outside the string until \(h_z(t)<0\).

\begin{figure}
    \centering
    \includegraphics[width=\linewidth]{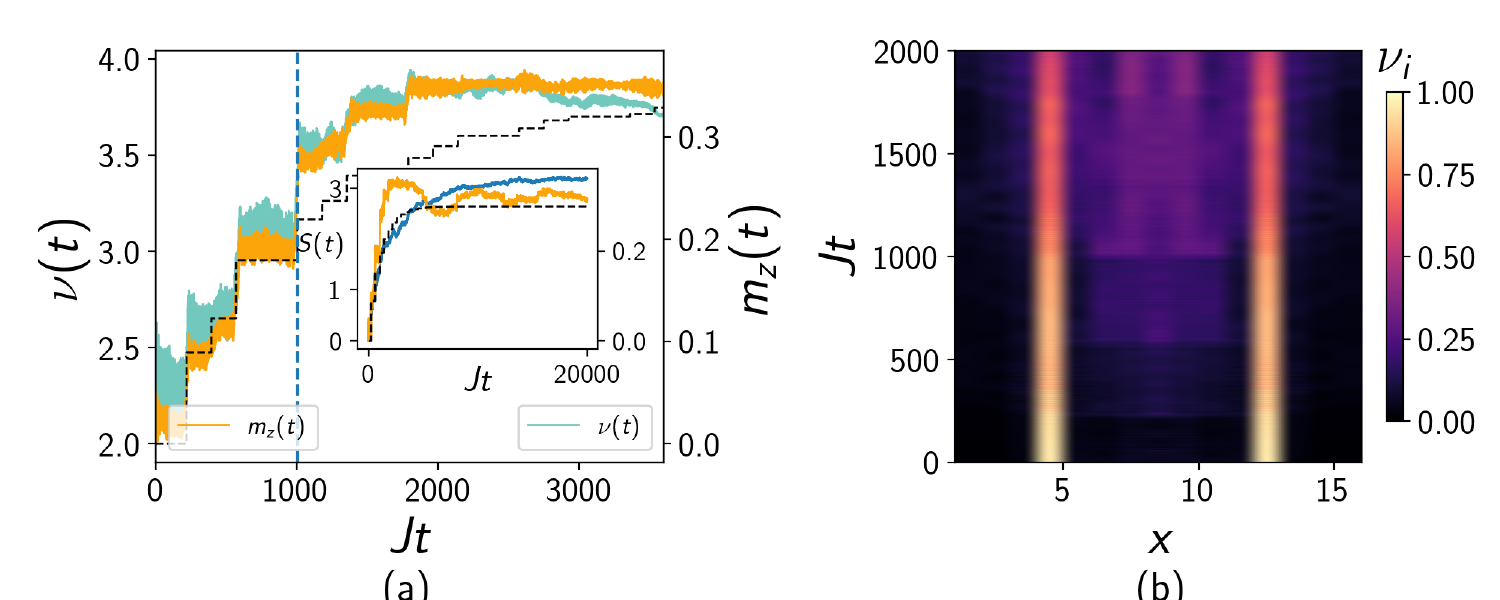}
    \caption{(a) Time evolution of the total domain-wall number \(\nu(t)\) (left axis) and the longitudinal magnetization per site \(m_z(t)\) (right axis). Vertical dashed lines mark the times \(t_c\) at which the drive crosses the \(q=3\) bubble resonance. (b) Spatiotemporal evolution of the local domain-wall density \(\nu_i(t)\). The color scale shows the increase in domain-wall density inside the initial string. The parameters are \(h_0=0.7J\), \(A=0.2J\), \(h_x=0.2J\), \(l_0=8\), \(\omega=0.008J\), and \(N=16\). All axes are dimensionless.}
    \label{fig:small_om_bubble}
\end{figure}

\emph{Resonance under slow driving.} For a slowly varying longitudinal field \(h_z(t)=h_0+A\cos(\omega t)\), with \(h_0>A\), a bubble of size \(q\) becomes resonant with the intact string when \(\epsilon_q(t)=4J-2qh_z(t)\) vanishes. The drive reaches this resonance if and only if \(h_0-A\leq 2J/q\leq h_0+A\), i.e., \(2J/q\) lies strictly inside the sweep window and the drive crosses the resonance twice per period \(T=2\pi/\omega\), first at 
\begin{equation}
t_c^{(q)}=\frac{1}{\omega}\cos^{-1}\bigl[(2J/q-h_0)/A\bigr],
\label{eq:tc}
\end{equation}
and second time at \(t=T-t_c^{(q)}\). At either endpoint of the window, the field touches the resonance once per period. Note that unlike in the ramp case of Ref.~\cite{sinha_prb_2021}, here the evolved state crosses the same bubble-nucleation resonance repeatedly, producing a step-like function (see Fig.~\ref{fig:small_om_bubble}).

For the parameters in Fig.~\ref{fig:small_om_bubble}(a), the sweep crosses both the \(q=3\) and \(q=4\) resonances. The magnetization per site \(m_z(t)\), shown on the right axis, changes in steps near the \(q=3\) crossings marked by the vertical dashed lines. These crossings recur at the same phases of each drive cycle, while the bubble populations evolve from one passage to the next. The \(q=4\) resonance produces no noticeable step at the chosen \(h_x\), consistent with the weaker coupling associated with a fourth-order spin-flip process.

The expected total number of domain walls, \(\nu(t)\), shown on the left axis of Fig.~\ref{fig:small_om_bubble}(a), also increases in steps at early times. The spatially resolved density \(\nu_i(t)\) in Fig.~\ref{fig:small_om_bubble}(b) shows that the additional domain-wall weight appears between the two initial walls and spreads across the string interior, with no appreciable increase outside the initial string. This spatial pattern identifies internal bubble nucleation as the origin of the early increase in \(\nu(t)\). Each bubble splits the string locally by creating a pair of domain walls, while its outer boundaries remain discernible.

At longer times, the half-chain entanglement entropy, shown on the left axis of the inset in Fig.~\ref{fig:small_om_bubble}(a), grows in steps before saturating at a finite value, showing qualitatively the same saturation behavior as \(m_z\) on the right axis of the inset. Over the same time scale, the initial string loses its spatial contrast in Fig.~\ref{fig:small_om_bubble}(b), and individual nucleation events become difficult to resolve. The entropy saturation and the loss of the initial string profile are consistent with relaxation toward a trapped regime under repeated driving.

To describe population transfer during repeated passages through a bubble resonance, we first consider a single bubble size \(q\). We retain the intact string and the \(M_q=l-q-1\) configurations in which a bubble of size \(q\) fits inside a string of length \(l\). Equal coupling to all allowed positions implies that the intact string couples only to the normalized symmetric bubble state, \(\ket{B_q}=M_q^{-1/2}\sum_j\ket{B_j^{(q)}}\). Between passages, we assume that position-dependent second-order energy shifts effectively dephase the bubble amplitudes and that coherence between the string and bubble sectors can be neglected. Under this assumption, the symmetric state carries a fraction \(1/M_q\) of the total bubble population. Let \(p_S^{(r)}\) denote the intact-string population after \(r\) passages through the \(q\)-bubble resonance. Following the LZ description of bubble nucleation in Ref.~\cite{sinha_prb_2021}, we denote by \(P_q\) the probability of transfer from the intact string to \(\ket{B_q}\) in a single passage. Taking \(P_q\) to be the same for both sweep directions gives
\begin{equation}
p_S^{(r+1)}=(1-P_q)p_S^{(r)}+\frac{P_q}{M_q}\bigl[1-p_S^{(r)}\bigr].
\end{equation}
The first term is the population that survives in the intact string, and the second is the population transferred back from the symmetric bubble state. For an initially intact string, \(p_S^{(0)}=1\), the recurrence gives
\begin{equation}
p_S^{(r)} =\frac{1}{M_q+1} +\frac{M_q}{M_q+1} \left[1-P_q\left(1+\frac{1}{M_q}\right)\right]^r.
\end{equation}
A resonance strictly inside the swept field interval is crossed twice per period, so \(r=2w\) after \(w\) complete drive cycles. A bubble of size \(q\) contains \(q\) spins flipped from down to up and therefore increases the longitudinal magnetization per site by \(2q/N\). For a single resonant bubble size, the magnetization after \(r\) passages is
\begin{equation}
 m_z^{(r)} =m_z(0)+\frac{2q}{N}\big [1-p_S^{(r)}\big ].
\label{eq:mz_r}
\end{equation}
The recurrence applies to any string long enough to accommodate the bubble. The predicted step heights depend on the passage probability \(P_q\), the number of allowed positions \(M_q\), and the chain length \(N\). For the parameters of Fig.~\ref{fig:small_om_bubble}(a), the sweep encounters both the \(q=3\) and \(q=4\) resonances. To include both channels within the same single-bubble approximation, we denote their populations by \(p_3\) and \(p_4\), with \(p_S+p_3+p_4=1\). At a crossing of the \(q\)-bubble resonance, the net population transferred from the string to that channel is \(\Delta p_q=P_q(p_S-p_q/M_q)\). We update \(p_q\) by \(+\Delta p_q\) and \(p_S\) by \(-\Delta p_q\), keeping the other bubble population fixed during that passage. Equation~\eqref{eq:mz_r} then generalizes to \(m_z=m_z(0)+2(3p_3+4p_4)/N\). The black dashed line on the right axis of Fig.~\ref{fig:small_om_bubble}(a) shows the passage-based estimate using \(P_3=0.238\) and \(P_4=0.088\)~\footnote{At $h_z=2J/q$ the intact string couples to each of the $M_q$ bubble states with $c_qh_x^q$, where $c_3=81/64$~\cite{sinha_prb_2021} and $c_4=16/9$ follows from fourth-order perturbation theory. It therefore couples only to $|B_q\rangle$, with $\sqrt{M_q}\,c_qh_x^q$. Applying the LZ result of Ref.~\cite{sinha_prb_2021} with the local sweep rate $|\dot h_z(t_c)|=A\omega|\sin\omega t_c|$ gives $P_q=1-\exp[-\pi M_qc_q^2h_x^{2q}/(qA\omega|\sin\omega t_c|)]$, i.e. $P_3=0.238$. The $q=4$ resonance lies at the turning point $h_0-A=2J/4$, where the sweep rate vanishes; expanding $h_z(t)$ to second order there gives $P_4=4\pi^2M_4c_4^2h_x^8(4A\omega^2)^{-2/3}\mathrm{Ai}^2(0)=0.088$.}. It captures the stepwise increase in magnetization (see the dashed line in Fig.~\ref{fig:small_om_bubble}(a)), although the inset shows deviations from the full numerical time evolution. This agreement supports the interpretation that successive resonant passages transfer population from the intact string into bubble configurations at early times.

\begin{figure}
    \centering
    \includegraphics[width=\linewidth]{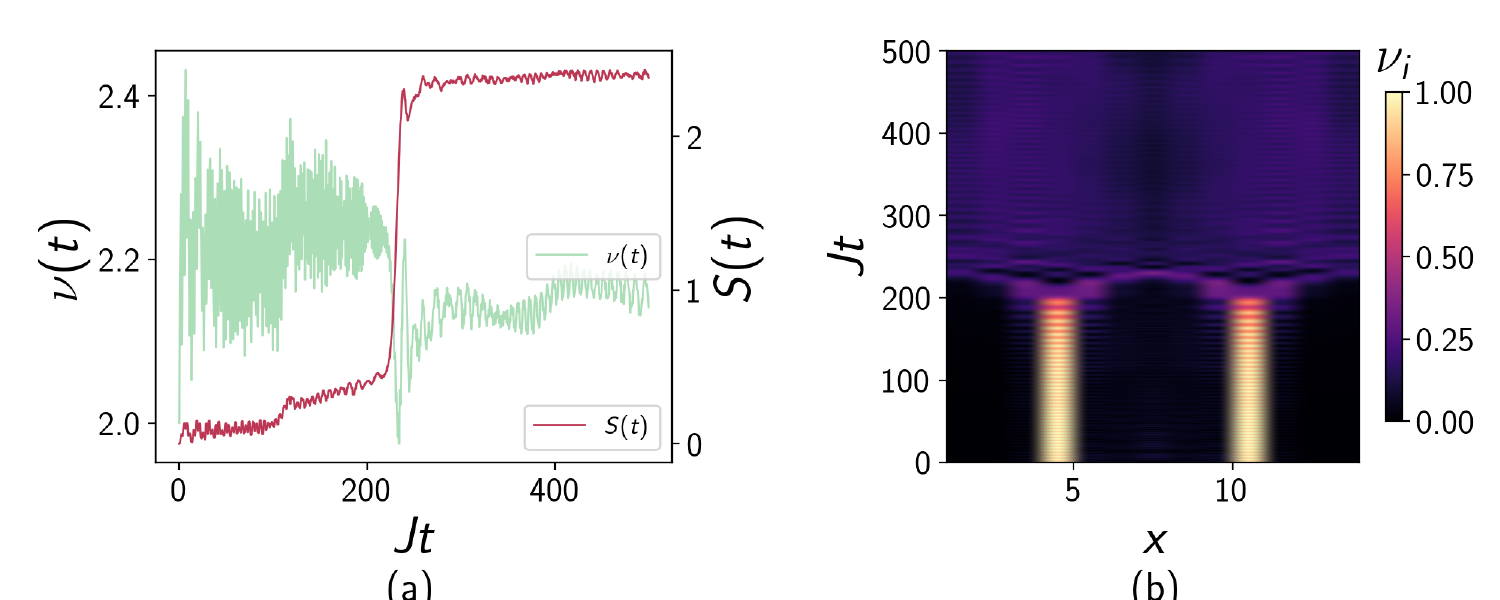}
    \caption{(a) Total domain-wall number \(\nu(t)\) (left axis) and half-chain entanglement entropy \(S(t)\) (right axis). The entropy rises sharply near the sign reversal of the longitudinal field \(h_z(t)\). (b) Spatiotemporal evolution of the local domain-wall density \(\nu_i(t)\). The peaks marking the initial string boundaries lose contrast as the field crosses zero and the string tension vanishes. Parameters are \(h_0=0.2J\), \(A=0.7J\), \(h_x=0.2J\), \(\omega=0.008J\), initial string length \(l_0=8\), and chain length \(N=14\). All axes are dimensionless.}
    \label{fig:neg_h}
\end{figure}

\emph{String dissolution at a field reversal.} We now consider a drive with \(0<h_0<A\), for which the longitudinal field \(h_z(t)=h_0+A\cos(\omega t)\) changes sign during each period. While \(h_z(t)>0\), the down-spin string forms a false-vacuum domain, and true-vacuum bubbles can nucleate in its interior, as shown in Fig.~\ref{fig:neg_h}(a). Near the first zero crossing at \(t_*=\omega^{-1}\cos^{-1}(-h_0/A)\), the two peaks in the local domain-wall density that mark the string boundaries lose their contrast (Fig.~\ref{fig:neg_h}(b)). Once the field becomes negative, it favors down spins, and the surrounding up-spin region becomes the false vacuum in which down-spin bubbles can nucleate. The original string boundaries remain indistinct over the negative-field interval shown.

The loss of spatial contrast can be understood from the potential governing the separation of the two walls. Relative to the up-spin background, a down-spin string of length \(l\) has a longitudinal-field energy \(E_v(l,t)=2h_z(t)l\). The energy change associated with moving a wall by one site is therefore \(2|h_z(t)|\), while the transverse field generates a hopping matrix element of magnitude \(h_x\). The potential is flat at \(t=t_*\), and the walls can move nearly freely over the interval in which \(2|h_z(t)|\lesssim h_x\). During a slow passage, this interval allows the wall positions and their separation to spread, erasing the spatial signature of the initial string. The half-chain entanglement entropy rises sharply over the same interval (Fig.~\ref{fig:neg_h}(a), right axis). The offset \(h_0\) thus determines whether the drive preserves the false-vacuum character of the string throughout the cycle. Choosing \(h_0>A\) keeps the string tension positive and allows repeated passages through an interior bubble resonance without reversing which spin orientation the field favors.

\section{Photon-assisted string dynamics at intermediate frequencies}
\label{sec:midium_drive}

At low frequencies, the longitudinal field sweeps slowly through the avoided crossings associated with bubble nucleation. Increasing the drive frequency at fixed amplitude shortens the time spent near each crossing, limiting adiabatic population transfer. We now examine how the drive frequency controls the motion of the two domain walls that bound the initial string.

\begin{figure}
    \centering
    \includegraphics[width=\linewidth]{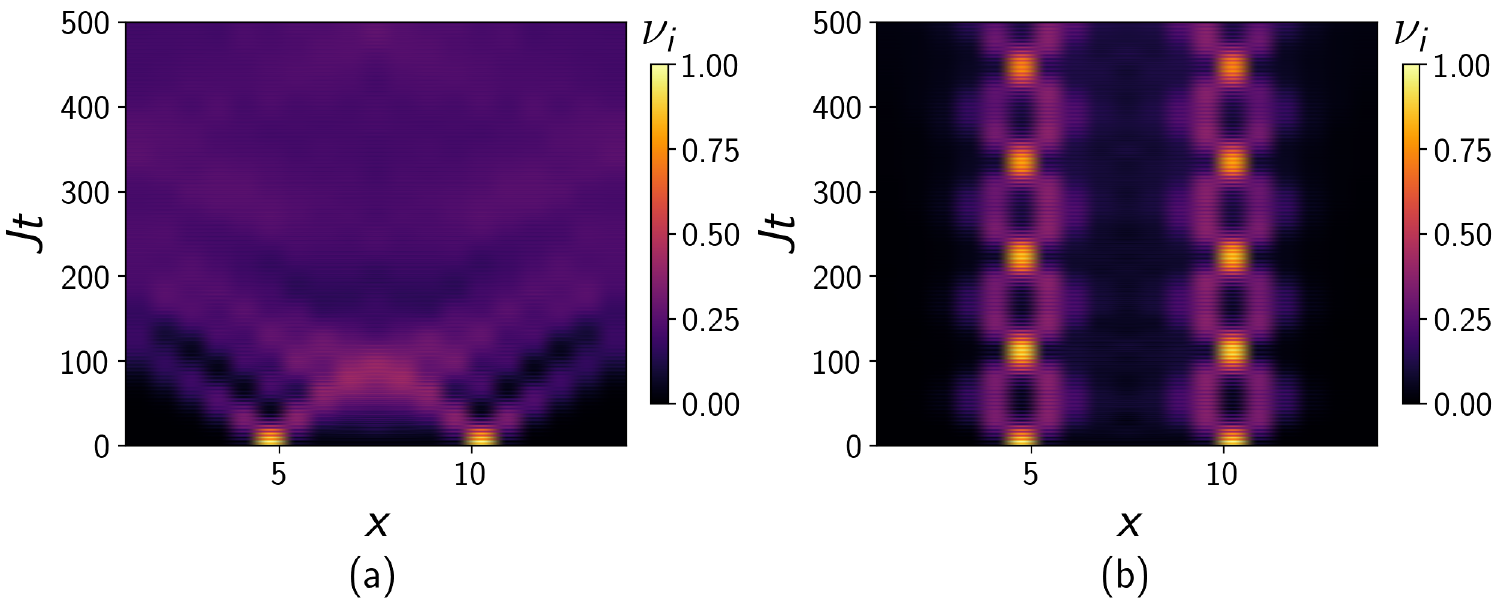}
    \caption{Spatiotemporal evolution of the local domain-wall density \(\nu_i(t)\). (a) At resonance, \(\omega=2h_0=1.4J\), the domain-wall wavefronts spread ballistically. (b) Off resonance, at \(\omega=1.45J\), the wavefronts undergo periodic oscillations characteristic of string breathing. Both panels use \(h_0=0.7J\), \(A=0.2J\), \(h_x=0.2J\), and an initial string of length \(l_0=8\) in a chain of \(N=20\) sites. All axes are dimensionless.}
    \label{fig:mid_freq_domain_wall}
\end{figure}

Figure~\ref{fig:mid_freq_domain_wall} shows the time evolution of the local domain-wall density \(\nu_i(t)\) as we vary \(\omega\) while keeping the remaining parameters fixed at the values used in Fig.~\ref{fig:small_om_bubble}. At \(\omega=2h_0\), the domain-wall density spreads across the chain (Fig.~\ref{fig:mid_freq_domain_wall}(a)). At the off-resonant frequency shown in Fig.~\ref{fig:mid_freq_domain_wall}(b), the walls undergo bounded oscillations, and the string alternately expands and contracts. We refer to this motion as \emph{string breathing}. The static field \(h_0=0.7J\) lies away from the static bubble-nucleation resonances \(h_0=2J/q\), but the spreading observed at \(\omega=2h_0\) instead points to a resonance involving motion of the existing walls. Moving either wall by one site changes the string length by one spin while preserving the number of walls. The corresponding change in longitudinal-field energy has magnitude \(2h_0\) for the static part of the Hamiltonian, so one drive quantum can bridge the energy difference when \(\omega=2h_0\). To isolate this photon-assisted process, we project the dynamics onto the two-domain-wall subspace spanned by the string states \(\ket{m,n}\).

In the intermediate-frequency regime, the drive frequency \(\omega\) is comparable to the exchange coupling \(J\) and the longitudinal-field scale \(h_0\). We write \(H(t)=H_0(t)+V\), where \(H_0(t)=-J\sum_i\sigma_i^z\sigma_{i+1}^z-h_z(t)\sum_i\sigma_i^z\) is diagonal in the computational basis and \(V=-h_x\sum_i\sigma_i^x\) is treated perturbatively for \(h_x\ll J,h_0\). Each two-domain-wall string state \(\ket{m,n}\) is an eigenstate of \(H_0(t)\). Relative to the fully polarized up-spin state, its energy depends on the endpoints \(m\) and \(n\) only through the string length \(l=n-m+1\) and is given by
\begin{equation}
    E_l(t)=4J+2l h_z(t)=4J+2l h_0+2l A\cos(\omega t).
\end{equation}
The two domain walls cost \(4J\), while the longitudinal field produces a linear confining potential with time-dependent slope \(2h_z(t)\). Within the two-domain-wall subspace, a single spin flip at a string boundary moves the corresponding wall by one site and couples strings of length \(l\) and \(l\pm1\). Now, starting from \(\ket{\Psi(0)}=\ket{m_0,n_0}\), we track the probability of observing each string configuration in the evolved state \(\ket{\Psi(t)}\), given by
\begin{equation}
P_{m,n}(t)=\bigl|\langle m,n | \Psi(t)\rangle\bigr|^2.
\label{eq:prob_mn}
\end{equation}
These probabilities can be obtained experimentally from site-resolved measurements in the \(\sigma^z\) basis. Summing over all allowed endpoint pairs with \(n-m+1=l\) gives the length-resolved population \(P_l(t)=\sum_{\,n-m+1=l}P_{m,n}(t)\), which allows us to follow population transfer between neighboring string lengths.

\begin{figure}
    \centering
    \includegraphics[width=\linewidth]{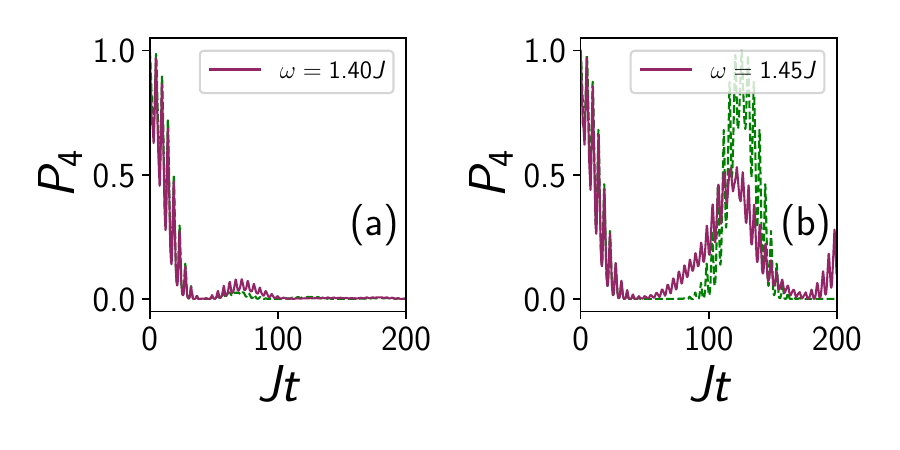}
    \caption{String-state probabilities \(P_{m,n}(t)\) from numerical evolution (solid lines) and the analytical two-wall approximation (dashed lines) for resonant driving (left panel) and off-resonant driving (right panel). The parameters are those of Fig.~\ref{fig:mid_freq_domain_wall}, except that the initial string length is \(l_0=4\). At resonance, the survival probability of the initial string falls to zero, in close agreement with the analytical prediction. Despite quantitative differences, the approximation captures the qualitative time dependence in both regimes. All axes are dimensionless.}
    \label{fig:prob}
\end{figure}

\emph{Evolution of the string state.} We first consider the dynamics generated by \(H_0(t)\). Since \([H_0(t),H_0(t')]=0\), the unperturbed propagator is \(U_0(t)=\exp[-i\int_0^t H_0(t')\,dt']\). Each string configuration \(\ket{m,n}\) is an eigenstate of \(H_0(t)\) and therefore acquires only a phase. Taking the energy of the fully polarized up-spin state as the reference, we obtain
\begin{equation}
U_0(t)\ket{m,n}=e^{-i\phi_l(t)}\ket{m,n},
\end{equation}
where \(\phi_l(t)=\int_0^t E_l(t')\,dt' =(4J+2lh_0)t+\frac{2lA}{\omega}\sin(\omega t)\) with \(l=n-m+1\). Within the two-domain-wall approximation, we expand the Schr\"odinger-picture state as
\begin{equation}
\ket{\Psi_2(t)} =\sum_{m\leq n}a_{m,n}(t)e^{-i\phi_l(t)}\ket{m,n},
\end{equation}
where \(a_{m,n}(t)\) are the interaction-picture amplitudes and the sum runs over the allowed two-wall configurations. Let \(\mathcal{P}_2\) project onto this subspace. The projected transverse field \(V_2=\mathcal{P}_2 V\mathcal{P}_2\) moves either endpoint of the string by one lattice site,
\begin{eqnarray}
 V_2\ket{m,n} =-h_x\Bigl( \ket{m-1,n}+\ket{m,n+1}\nonumber \\ +\ket{m+1,n}+\ket{m,n-1}\Bigr),
\label{eq:V}
\end{eqnarray}
with any move that leaves the subspace omitted. The first two terms increase the string length by one, and the last two decrease it by one. Moving the left or right endpoint produces distinct configurations even when the resulting strings have the same length. A bulk spin flip strictly inside the string can create an additional pair of domain walls at an energy cost \(4J-2h_z(t)\), while an isolated flip in the surrounding up-spin region costs \(4J+2h_z(t)\). The projection neglects these pair-creation processes. Substituting the expansion into the projected Schr\"odinger equation and using \(\dot{\phi}_l(t)=E_l(t)\) cancels the diagonal energy terms. The amplitudes then satisfy
\begin{equation}
 \begin{aligned}
i\dot a_{m,n}(t) ={}&-h_x e^{i\Theta(t)} \bigl[a_{m+1,n}(t)+a_{m,n-1}(t)\bigr] \\ &-h_x e^{-i\Theta(t)} \bigl[a_{m-1,n}(t)+a_{m,n+1}(t)\bigr],
\end{aligned}
\label{eq:st_m}
\end{equation}
where the phase difference between neighboring string lengths is
\begin{equation}
\Theta(t)=\phi_{l+1}(t)-\phi_l(t) =2h_0t+\frac{2A}{\omega}\sin(\omega t).
\end{equation}
This phase is independent of \(l\) because the longitudinal-field energy is linear in the string length. For an initially localized string \(\ket{m_0,n_0}\), the two endpoints evolve independently as long as their wave packets have negligible weight near contact or the ends of the chain. In this regime, we write \(a_{m,n}(t)\simeq u_m(t)v_n(t)\), and Eq.~(\ref{eq:st_m}) separates into
\begin{equation}
\begin{aligned}
i\dot u_m &=-h_x\bigl[e^{i\Theta(t)}u_{m+1}
+e^{-i\Theta(t)}u_{m-1}\bigr],\\ i\dot v_n &=-h_x\bigl[e^{i\Theta(t)}v_{n-1} +e^{-i\Theta(t)}v_{n+1}\bigr],
\end{aligned}
\label{eq:uv}
\end{equation}
with \(u_m(0)=\delta_{m,m_0}\) and \(v_n(0)=\delta_{n,n_0}\). Each equation describes a particle hopping on a one-dimensional lattice. The hopping phases have opposite signs for the two walls because an outward step to the left at one endpoint and an outward step to the right at the other both increase the string length.

On an infinite lattice, Eq.~(\ref{eq:uv}) can be solved by Fourier transformation. For the right wall, we write \(v_n(t)=\int_{-\pi}^{\pi}(dq/2\pi)\,e^{iqn}\tilde v_q(t)\), which gives \(i\dot{\tilde v}_q=-2h_x\cos[q-\Theta(t)]\tilde v_q\). The time dependent solution can be obtained, and transforming back to real space yields the endpoint amplitudes
\begin{equation}
\begin{aligned}
u_m(t) &=i^{d_1}e^{id_1\alpha(t)}\mathcal{J}_{d_1}\bigl(\rho(t)\bigr),\\ v_n(t) &=i^{d_2}e^{id_2\alpha(t)}\mathcal{J}_{d_2}\bigl(\rho(t)\bigr),
\end{aligned}
\end{equation}
where \(d_1=m_0-m\) and \(d_2=n-n_0\) are the signed outward displacements of the left and right endpoints, respectively and \(\mathcal{J}_n\) is the \(n\)-th order Bessel function. The resulting amplitude for the string configuration \(\ket{m,n}\) is given by
\begin{equation}
a_{m,n}(t)\simeq i^{d_1+d_2}e^{i(d_1+d_2)\alpha(t)} \mathcal{J}_{d_1}\big(\rho(t)\big) \mathcal{J}_{d_2}\big(\rho(t)\big),
\label{eq:amn}
\end{equation}
and the probability of obtaining this string is given by
\begin{equation}
P_{m,n}(t)\simeq \mathcal{J}_{d_1}^{\,2}\bigl(\rho(t)\bigr) \mathcal{J}_{d_2}^{\,2}\bigl(\rho(t)\bigr).
\label{eq:Pmn}
\end{equation}
The detailed solution can be found in Appendix~\ref{app:probability}.

\begin{figure*}
    \centering
    \includegraphics[width=\linewidth]{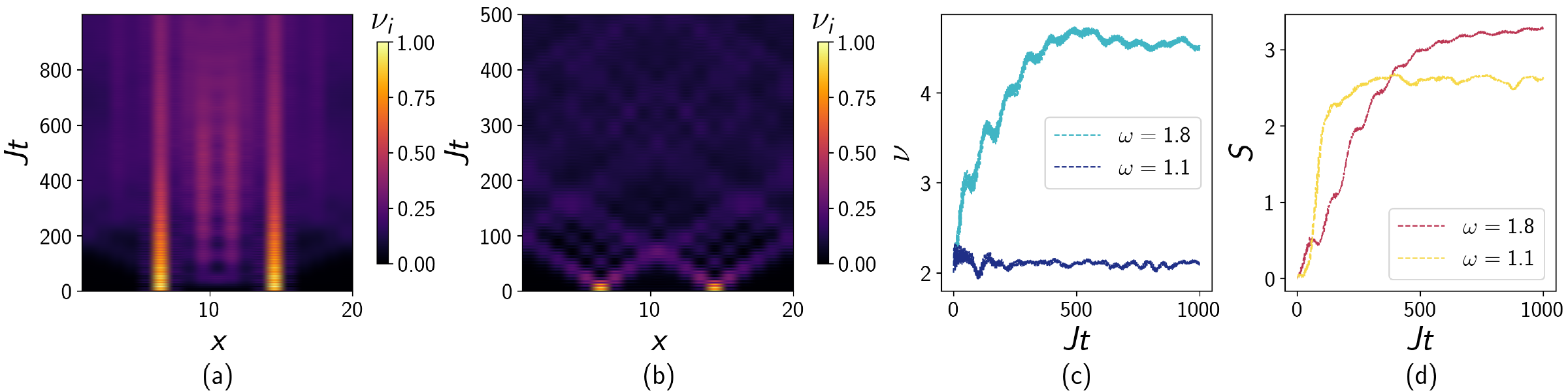}
    \caption{Spatiotemporal evolution of the local domain-wall density \(\nu_i(t)\) during (a) photon-assisted string breaking at \(\omega=1.8J\) and (b) photon-assisted string spreading at \(\omega=1.1J\). Panels (c) and (d) show the time evolution of the total domain-wall number \(\nu(t)\) and the half-chain entanglement entropy \(S(t)\), respectively. In both panels, the lighter curve denotes string breaking and the darker curve denotes string spreading. The parameters are \(h_0=0.55J\), \(A=0.2J\), \(l_0=8\), \(h_x=0.2J\), and \(N=20\). All axes are dimensionless.}
    \label{fig:ex_hop_break}
\end{figure*}

The comparison of the analytical probabilities (dashed lines) with the full numerical evolution (solid lines) for an initial string of length \(l_0=n_0-m_0+1=4\) is performed in Fig.~\ref{fig:prob}. For a configuration reached by equal outward displacements \(d_1=d_2=d\), the final length is \(l=l_0+2d\), and Eq.~\eqref{eq:Pmn} reduces to \(P_{m_0-d,n_0+d}(t)\simeq\mathcal{J}_d^4(\rho(t))\). The survival probability of the initial configuration corresponds to \(d=0\). At the one-photon resonance \(\omega=2h_0\), the phase factor \(e^{i\Theta(t)}\) has a time-independent Fourier component \(\mathcal{J}_{-1}(2A/\omega)\). When this component is nonzero, \(\Phi(t)\) acquires a term proportional to \(t\), so the endpoint distributions broaden. This accounts for the qualitative agreement in Fig.~\ref{fig:prob}(a) and (b): the initial-string probability decreases for an initial string length \(l_0=4\). Each hop changes the length by one site, allowing the distribution to spread over many string lengths while retaining two domain walls in the projected model. Away from the photon resonances, \(\Phi(t)\) remains bounded. The endpoint motion is then bounded as well, and recurrent transfer of probability back toward the initial configuration gives rise to string breathing as in Fig.~\ref{fig:prob}(b).

\emph{Photon-assisted spreading.} The drive frequency controls the spreading of the string endpoints through the accumulated hopping phase \(\Phi(t)=\int_0^t e^{i\Theta(t')}\,dt'\). Using the Jacobi-Anger expansion with \(\beta=2A/\omega\), we obtain
\begin{equation}
\Phi(t)=\sum_{k=-\infty}^{\infty}\mathcal{J}_k(\beta)\, \frac{e^{i(2h_0+k\omega)t}-1}{i(2h_0+k\omega)}.
\label{eq:Phisum}
\end{equation}
Each harmonic represents a photon-assisted hopping channel. For \(h_0>0\), the harmonic \(k=-p\) becomes resonant when \(p\) drive quanta bridge the energy difference between neighboring string lengths, given by
\begin{equation}
    p\omega=2h_0,\qquad p=1,2,3,\ldots\,.
    \label{eq:res_con}
\end{equation}
At resonance, the corresponding factor in Eq.~(\ref{eq:Phisum}) has the limit \(\lim_{\delta\to0}(e^{i\delta t}-1)/(i\delta)=t\), while all other harmonics remain bounded. Thus, \(\Phi(t)=\mathcal{J}_{-p}(\beta)t+\mathcal{O}(1)\). For nonzero \(\mathcal{J}_{-p}(\beta)\), the width of each endpoint distribution grows linearly in time, giving ballistic spreading within the two-domain-wall approximation until wall contact or finite-chain boundaries become relevant.

Figure~\ref{fig:mid_freq_domain_wall}(a) illustrates this mechanism at the one-photon resonance \(\omega=2h_0\), where motion of the original walls spreads the domain-wall density across the chain. Away from all photon-assisted resonances, every term in Eq.~\eqref{eq:Phisum} remains bounded. The resulting oscillations in the endpoint distributions account for the string breathing observed in Fig.~\ref{fig:mid_freq_domain_wall}(b). At slightly off-resonant frequencies, with \(\delta=2h_0-p\omega\) the contribution to the accumulated phase can be approximated as
\begin{equation}
    |\Phi|\simeq|\mathcal J_p(\beta)|\,\frac{|\sin(\delta t/2)|}{|\delta|/2},
\end{equation}
which indicates periodic evolution of the string. More precisely, the string grows linearly for $t\ll 1/|\delta|$, then turns into breathing with a period $2\pi/|\delta|$ and a maximum spread of $\rho_{\max}\simeq4h_x|\mathcal J_p|/|\delta|$.

\emph{Photon-assisted string breaking.} The periodic drive can induce transitions that create an additional pair of domain walls. Flipping \(q\) consecutive down spins strictly inside the initial string nucleates an up-spin bubble and splits the string into two daughter strings. In the weak-transverse-field limit, the energy difference between the bubble configuration and the intact string is \(4J-2qh_0\). The cost of the new wall pair is \(4J\), while the \(q\) flipped spins lower the longitudinal-field energy by \(2qh_0\). A photon-assisted transition becomes resonant when this energy difference matches an integer multiple of the drive frequency,
\begin{equation}
p\omega=\left|4J-2qh_0\right|, \qquad p=1,2,\ldots,
\label{eq:st_brk_crt}
\end{equation}
where \(p\) is the number of drive quanta exchanged. An interior bubble of size \(q\) requires an initial string length \(l\geq q+2\), leaving at least one down spin on either side. The comparison of the spatially resolved domain-wall density at two drive frequencies for an initial string of length \(l_0=8\) and a static field \(h_0=0.55J\) is shown in Fig.~\ref{fig:ex_hop_break}. At \(\omega=1.8J\), a two-spin bubble satisfies the one-photon resonance condition, \(4J-2(2)h_0=1.8J=\omega\). More precisely, Fig.~\ref{fig:ex_hop_break}(a) shows additional domain-wall weight appearing inside the initial string, consistent with bubble nucleation and the subsequent propagation of the string fragments. On the other hand, at \(\omega=1.1J=2h_0\), one drive quantum matches the energy required to move an existing wall by one site. The domain-wall density then spreads across the chain with no appreciable creation of additional walls, as seen in Fig.~\ref{fig:ex_hop_break}(b).

\emph{Distinguishing photon-assisted spreading from string breaking.} String spreading changes the separation of the original domain walls, whereas string breaking creates an additional pair. We distinguish these processes by tracking the total domain-wall number \(\nu(t)\), the half-chain entanglement entropy \(S(t)\), and the distribution of string lengths within the two-wall sector. In Fig.~\ref{fig:ex_hop_break}(c) we plot \(\nu(t)\) which remains close to its initial value, \(\nu(0)=2\), at the spreading resonance. On the other hand at the breaking resonance, \(\nu(t)\) increases as configurations containing an additional domain-wall pair acquire population.

The two processes also produce different entanglement dynamics over the time interval as shown in Fig.~\ref{fig:ex_hop_break}(d). At the spreading resonance, \(S(t)\) remains small until a domain-wall wavefront reaches the bipartition cut, after which it rises rapidly and approaches a plateau. At the \(p\)-photon resonance, the independent-wall solution gives the wavefront speed \(v_p=2h_x|\mathcal{J}_p(2A/\omega)|\), in units of the lattice spacing per unit time. For a cut initially separated from the nearest wall by \(d=4\) sites, the estimated onset time is \(t_{\text{on}}\simeq d/v_p\).  At the two-spin breaking resonance, \(S(t)\) grows more gradually as population enters the four-wall sector. This difference is consistent with the perturbative order of the two processes. At fixed drive parameters, resonant endpoint hopping is first order in \(h_x\), giving a characteristic time proportional to \(h_x^{-1}\). Nucleation of a \(q=2\) bubble through off-resonant intermediate states is second order in \(h_x\), giving a characteristic transfer time proportional to \(h_x^{-2}\).

To quantify spreading within the surviving two-wall population, we use the length-resolved population, \(P_l(t)\) from Eq.~\eqref{eq:prob_mn}. For a configuration \(s\) with two domain walls, all down spins form a single domain of length \(l(s)=n-m+1\), we introduce the \(b\)-th moment of the two-wall sector, defined as \(\langle l^b\rangle(t)={\sum_l l^bP_l(t)}/{\sum_lP_l(t)}\). The conditional standard deviation of the string length is given by,
\begin{eqnarray}
\sigma_l(t) =\sqrt{\langle l^2\rangle(t)-\langle l\rangle^2(t)},
\end{eqnarray}
which measures the spread of the wall separation. Dividing by \(\sum_lP_l(t)\) removes the weight lost to pair creation. The width \(\sigma_l(t)\) measures the spread in their separation and is insensitive to a common translation of both walls. In the independent-wall approximation, Eq.~\eqref{eq:Pmn}, the outward displacements \(d_1\) and \(d_2\) are independent, each distributed as \(\mathcal{J}_d^2(\rho)\) with \(l=l_0+d_1+d_2\). Using \(\sum_d d\,\mathcal{J}_d^2(\rho)=0\) and \(\sum_d d^2\mathcal{J}_d^2(\rho)=\rho^2/2\), we find \(\langle l\rangle=l_0\) and \(\mathrm{Var}(l)=\mathrm{Var}(d_1)+\mathrm{Var}(d_2)=\rho^2\), hence
\begin{equation}
    \sigma_l(t)\simeq \rho(t)=2h_x|\Phi(t)|.
    \label{eq:sig_l_growth}
\end{equation}
At the spreading resonance as in Eq.~\eqref{eq:res_con}, \(\sigma_l(t)\) therefore grows linearly in time until wall contact or finite-chain boundaries become relevant as \(\Phi(t)\sim\mathcal{J}_{-p}(\beta)t\) near resonance. On the other hand at the breaking resonance, the two-wall length distribution shows no comparable ballistic broadening. Note that Eq.~\eqref{eq:sig_l_growth}, depicts a linear growth with time, but for a finite-size system, such growth saturates to a finite value determined by the geometry.

\begin{figure}
    \centering
    \includegraphics[width=\linewidth]{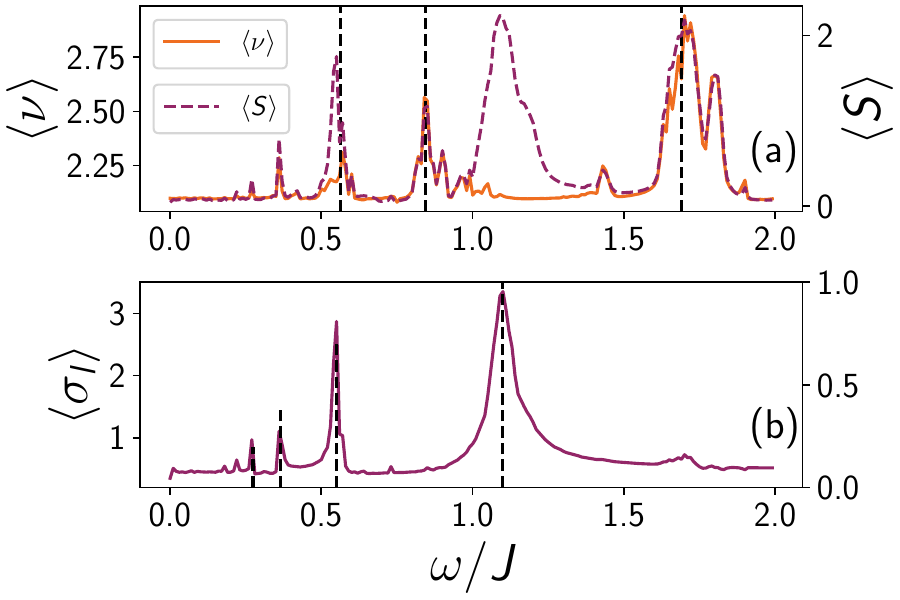}
    \caption{The upper panel shows the time-averaged total domain-wall number \(\langle\nu\rangle\) (left axis) and half-chain entanglement entropy \(\langle S\rangle\) (right axis) as functions of the drive frequency \(\omega\). The lower panel shows the time-averaged standard deviation of the string length, \(\langle\sigma_l\rangle\), evaluated in the two-domain-wall sector. Its peaks identify the photon-assisted string-spreading resonances at \(\omega=2h_0/p\), with \(p=1,2,\ldots\) using vertical dashed lines. All time averages are taken over \(t\in[200,500]\). The parameters are \(h_0=0.55J\), \(A=0.2J\), \(h_x=0.2J\), an initial string length of \(l_0=4\), and a chain length of \(N=14\). All axes are dimensionless.}
    \label{fig:hop_break}
\end{figure}

Now to distinguish spreading from breaking, we perform a frequency scan; more precisely, we average each observable over the same time window, given as
\begin{equation}
 \big \langle {X}\big \rangle
 =\frac{1}{t_f-t_i}\int_{t_i}^{t_f}X(t')\,dt', \quad X\in\{\nu,\sigma_l,S\},
\end{equation}
and the growth of these observables signals the resonance conditions as a function of frequency. The upper panel of Fig.~\ref{fig:hop_break} shows \(\langle {\nu} \rangle\) on the left axis and \(\langle {S} \rangle\) on the right. The peaks in \(\langle {\nu} \rangle\) occur near the two-spin breaking resonances \(|4J-2qh_0|=p\omega\), with \(q=2\) and \(p=1,2\), marked by vertical dashed lines. At these frequencies, the drive supplies the energy required to nucleate a bubble inside the string. The corresponding peaks in \(\langle {S} \rangle\) accompany the creation of an additional wall pair.

The lower panel of Fig.~\ref{fig:hop_break} shows that \(\langle {\sigma_l} \rangle\) peaks near the hopping resonances \(p\omega=2h_0\), where \(p\) drive quanta bridge the energy difference between adjacent string lengths. The maximum height of the peak corresponds to \(p=1\) while the peak height decreases with increasing \(p\) which is a consequence of the Bessel-function scaling as \(\mathcal{J}_p(\beta)\sim (\beta/2)^p/p!\). At the resolved spreading peaks, \(\langle {\nu} \rangle\) remains close to two while the distribution of wall separations broadens (see the upper panel). This combination identifies spreading of the original string with little pair creation and accounts for the additional peak in \(\langle {S} \rangle\) away from the breaking frequencies. Entanglement thus responds to both processes, while the joint behavior of \(\langle {\nu} \rangle\) and \(\langle {\sigma_l} \rangle\) distinguishes pair creation from resonant endpoint motion.

\section{High-frequency driving}
\label{sec:large_drive}

We now consider the high-frequency regime, \(\omega\gg J,h_x,|h_z(0)|\), in which the drive period \(T=2\pi/\omega\) is short compared with the characteristic timescales of the string dynamics. To isolate the effect of the rapidly oscillating longitudinal field, we introduce the rotation
\begin{equation}
U_R(t)=\exp\left[i g(t)\sum_i\sigma_i^z\right], \quad g(t)=\frac{A}{\omega}\sin(\omega t).
\end{equation}
With the convention \(H'(t)=U_R^\dagger(t)H(t)U_R(t)-iU_R^\dagger(t)\partial_t U_R(t)\), the derivative term contributes \(+\dot g(t)\sum_i\sigma_i^z\), which cancels the oscillating longitudinal field. The rotating-frame Hamiltonian is therefore
\begin{equation}
    \begin{aligned}
H'(t)=&-J\sum_i\sigma_i^z\sigma_{i+1}^z-h_0\sum_i\sigma_i^z \\&-h_x\sum_i\left[ \sigma_i^x\cos\bigl(2g(t)\bigr)
 +\sigma_i^y\sin\bigl(2g(t)\bigr) \right].
\end{aligned}
\end{equation}
In this frame, the longitudinal field produces a static string tension \(2h_0\), while the transverse field rotates in the \(xy\) plane. Since \(U_R(t)\) is diagonal in the string basis, it changes each string amplitude only by a phase. Moreover, \(U_R(0)=U_R(T)=\mathbb{I}\), so the laboratory and rotating frames coincide at stroboscopic times.

To leading order in the high-frequency expansion, the effective Hamiltonian is the period average of \(H'(t)\),
\begin{equation}
    \begin{aligned}
        H_{\mathrm{eff}}^{(0)}
        &=\frac{1}{T}\int_0^T H'(t)\,dt \\
        &=-J\sum_i\sigma_i^z\sigma_{i+1}^z
          -h_0\sum_i\sigma_i^z
          -h_x\mathcal{J}_0\!\left(\frac{2A}{\omega}\right)
           \sum_i\sigma_i^x ,
    \end{aligned}
\end{equation}
where \(\mathcal{J}_0\) is the Bessel function of the first kind of order zero. The effective Hamiltonian thus has the same form as the static Ising Hamiltonian, with a renormalized transverse field \(h_x^{\mathrm{eff}}=h_x\mathcal{J}_0(2A/\omega)\). For weak \(h_x^{\mathrm{eff}}\), the energy difference between an intact string and a string containing an interior bubble of \(q\) spins is \(4J-2qh_0\) to leading order. The mean field \(h_0\) therefore sets the bare resonance position, while \(h_x^{\mathrm{eff}}\) controls the coupling between the two configurations.

\begin{figure}
    \centering
    \includegraphics[width=\linewidth]{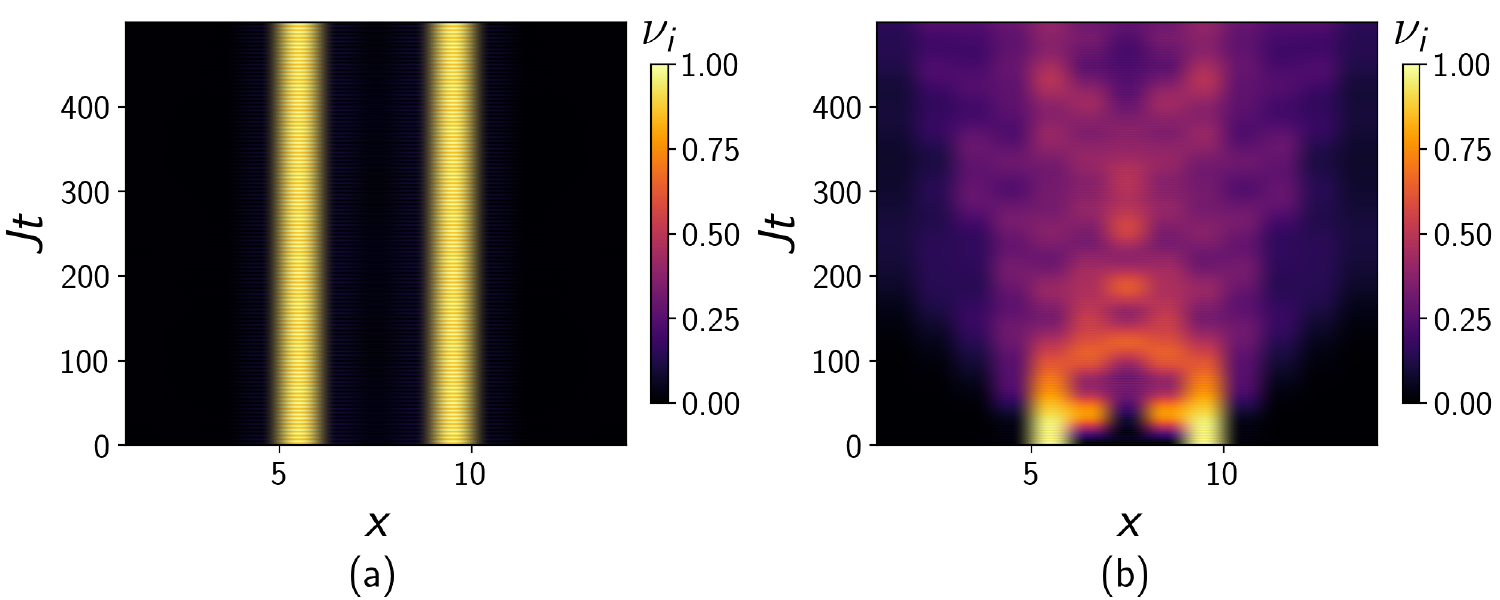}
    \caption{Spatiotemporal evolution of the local domain-wall density \(\nu_i(t)\) in the high-frequency regime, \(\omega\gg J,|h_z(t)|\). (a) Off resonance, at \(h_0=0.7J\), the initial string remains intact over the time shown. (b) At \(h_0=J\), the string breaks through resonant nucleation of a two-spin bubble. Both panels use \(A=0.2J\), \(\omega=11.45J\), an initial string length of \(l_0=4\), \(h_x=0.2J\), and a chain length of \(N=14\). All axes are dimensionless.}
    \label{fig:large_freq}
\end{figure}

In Fig.~\ref{fig:large_freq}, we illustrate this distinction in string dynamics. At \(h_0=0.7J\), the string remains predominantly intact over the time interval shown in the left panel. At \(h_0=J\), the system satisfies the string-breaking condition of the time-independent Hamiltonian~\cite{verdel_prb_2020}, and the string breaks through the nucleation of a two-spin bubble (see Fig.~\ref{fig:large_freq}(b)). On the other hand, if \(h_z(t)\) passes through \(J\) during a fast drive cycle, that instantaneous crossing alone is insufficient to produce appreciable resonant transfer. In the high-frequency regime studied here, string breaking is governed by the detuning of the period-averaged Hamiltonian, which is the same as the static Hamiltonian with a modified transverse field.

Note that it is possible to choose parameters such that \(\mathcal{J}_0(2A/\omega)=0\), which sets the effective transverse-field strength to zero even if the resonance condition of a time-independent Hamiltonian is chosen. Hence, the hopping strength of a string vanishes, and the initial string is an eigenstate of \(H_{\mathrm{eff}}^{(0)}\), freezing the string dynamics.

\section{Conclusion}
\label{sec:conclusion}

We have shown that the frequency of a periodically modulated longitudinal field controls how a string evolves in a quantum Ising chain. Under slow driving, a string of reversed spins can break when the instantaneous field brings it into resonance with a configuration containing a true-vacuum bubble. For a bubble of \(q\) spins, the field compensates the energy cost of creating two domain walls at \(h_z(t)\simeq 2J/q\). The initial string must have length \(l_0\geq q+2\) to accommodate the bubble and leave a daughter string on either side. Repeated passages through this resonance account for the stepwise changes in magnetization and domain-wall number. When the field reverses sign, the string tension vanishes briefly, allowing the original walls to spread and the string to lose its spatial contrast.

At intermediate frequencies, the drive can selectively excite two processes with distinct energy costs. Moving an endpoint by one site changes the longitudinal-field energy by \(2h_0\), giving the photon-assisted spreading resonance \(\omega=2h_0/p\), where \(p\) is the number of drive quanta exchanged. Within the two-wall description, the string-length distribution broadens ballistically at resonance and undergoes bounded breathing oscillations away from resonance. Creating a bubble in the string interior also costs the exchange energy of a new wall pair, shifting the resonance frequency that leads to string breaking. These mechanisms can be distinguished by measuring the wall number (\(\nu\)) together with the width of the string-length distribution (\(\sigma_l\)) in the two-wall sector. At a spreading resonance, \(\sigma_l\) grows while \(\nu\) remains close to two. At a breaking resonance, the appearance of additional walls inside the initial string identifies its fragmentation. Both processes generate entanglement, and their different growth timescales are more informative than the time-averaged entropy, which peaks at both types of resonance.

At high frequencies, the leading period-averaged Hamiltonian recovers the static Ising model with a dressed transverse field. In this regime, the mean longitudinal field sets the leading bubble resonance, while the dressed transverse field controls the coupling to the broken-string configurations. Tuning this field can therefore suppress string breaking to leading order even at resonance. Together, these results give a frequency-dependent prescription for controlling a confined string and a direct way to identify the resulting dynamics from site-resolved spin measurements. These results will be useful for experimental control of string breaking in quantum simulators.

\begin{acknowledgments}
This research was carried out and financed within the framework of the second Swiss Contribution MAPS (Grant No.~230870). We acknowledge Polish high-performance computing infrastructure PLGrid for awarding this project access to the LUMI supercomputer, owned by the EuroHPC Joint Undertaking, hosted by CSC (Finland) and the LUMI consortium through PLL/2026/10/019458. The authors acknowledge the use of generative AI (Claude Opus 5.5 and Gemini) to check the manuscript and to improve writing style.
\end{acknowledgments}

\appendix
\section{String production probability during evolution}
\label{app:probability}
In this section, we derive the analytical form of the production of each string in the dynamics. On an infinite lattice, Eq.~(\ref{eq:uv}) can be solved by Fourier transformation. For the right wall, we write \(v_n(t)=\int_{-\pi}^{\pi}(dq/2\pi)\,e^{iqn}\tilde v_q(t)\), which gives 
\begin{equation}
    i\dot{\tilde v}_q=-2h_x\cos[q-\Theta(t)]\tilde v_q.
\end{equation}
The solution of the above equation is given by
\begin{equation}
\tilde{v}_q(t)=\tilde v_q(0)\exp\Big[2ih_x\!\int_0^t\cos\big(q-\Theta(t')\big)dt'\Big],
\label{eq:v_q}
\end{equation}
where, from the initial condition, we obtain \(\tilde v_q(0)=\sum_n e^{-iqn}v_n(0)=e^{-iqn_0}\), since \(v_n(0)=\delta_{n,n_0}\). Now the time integral term in Eq.~\eqref{eq:v_q} is expressed as
\begin{eqnarray}
\int_0^t\cos(q-\Theta)dt'&=&{\rm Re}\Big[e^{iq}\int_0^t e^{-i\Theta(t')}dt'\Big]\nonumber\\ &=&{\rm Re}\big[e^{iq}\Phi^*\big]\nonumber\\&=&{\rm Re}\big[|\Phi|e^{i(q-\alpha)}\big]=|\Phi|\cos(q-\alpha),\nonumber\\
\end{eqnarray}
where we define \(\Phi(t)=|\Phi(t)|e^{i\alpha(t)}\) and \(\rho(t)=2h_x|\Phi(t)|\), and Eq.~\eqref{eq:v_q} simplifies as
\begin{equation}
\tilde v_q(t) =e^{-iqn_0}\exp\left[i\rho(t)\cos\bigl(q-\alpha(t)\bigr)\right].
\end{equation}
In order to obtain the solution in real space, one needs to perform an inverse Fourier transform which is given by
\begin{eqnarray}
v_n=\sum_s i^s\mathcal J_s(\rho)e^{-is\alpha}\int_{-\pi}^{\pi}\frac{dq}{2\pi}e^{iq(n-n_0+s)}\nonumber
\\=\sum_s i^s\mathcal J_s(\rho)e^{-is\alpha}\,\delta_{s,-(n-n_0)},
\end{eqnarray}
where we use the Jacobi-Anger expansion, given as \(e^{i\rho\cos\varphi}=\sum_{s\in\mathbb{Z}}i^s\mathcal{J}_s(\rho)e^{is\varphi}\). Applying the same procedure to \(u_m\), the endpoint amplitudes are given by
\begin{equation}
\begin{aligned}
u_m(t) &=i^{d_1}e^{id_1\alpha(t)}\mathcal{J}_{d_1}\big (\rho(t)\big ),\\ v_n(t) &=i^{d_2}e^{id_2\alpha(t)}\mathcal{J}_{d_2}\big (\rho(t)\big),
\end{aligned}
\end{equation}
where \(d_1=m_0-m\) and \(d_2=n-n_0\) are the signed outward displacements of the left and right endpoints, respectively. The resulting amplitude for the string configuration \(\ket{m,n}\) is given as
\begin{equation}
a_{m,n}(t)\simeq i^{d_1+d_2}e^{i(d_1+d_2)\alpha(t)} \mathcal{J}_{d_1}\big(\rho(t)\big) \mathcal{J}_{d_2}\big(\rho(t)\big),
\end{equation}
and its probability of obtaining a string is given by
\begin{equation}
P_{m,n}(t)\simeq \mathcal{J}_{d_1}^{2}\big (\rho(t)\big ) \mathcal{J}_{d_2}^{2}\big (\rho(t)\big ).
\end{equation}

Now one can observe that the endpoint evolution depends on the accumulated phase \(\Phi(t)=\int_0^t e^{i\Theta(t')}dt'\) which can be evaluated  by defining \(\beta=2A/\omega\), as
\begin{eqnarray}
\Phi(t)=\int_0^t e^{i\Theta} dt'=\sum_k\mathcal J_k(\beta)\int_0^t e^{i(2h_0+k\omega)t'}dt'\nonumber \\=\sum_k\mathcal J_k(\beta)\,\frac{e^{i(2h_0+k\omega)t}-1}{i(2h_0+k\omega)},
\end{eqnarray}
where we have used the Jacobi-Anger identity, \(
e^{i\beta\sin\omega t}=\sum_{k=-\infty}^{\infty}\mathcal J_k(\beta)e^{ik\omega t}\).

\bibliography{ref.bib}
\end{document}